\documentclass[journal=jacsat,manuscript=article]{achemso}

\usepackage{chemformula} % Formula subscripts using \ch{}
\usepackage[T1]{fontenc} % Use modern font encodings
\usepackage{graphicx}
\usepackage{soul} % the author added
\soulregister\cite7

\usepackage{longtable}
\usepackage{siunitx}
\usepackage{bm}
\usepackage{amsfonts}
\author{Yusuke Tamura}
\author{Kairi Masuda}
\email{kairi.masuda.c5@tohoku.ac.jp}%, kairi.masuda@imm.ox.ac.uk}
\author{Shin Kiyohara}
\author{Yu Kumagai}
\affiliation[Tohoku University]
{Institute for Materials Research, Tohoku University, 2-1-1 Katahira, Aoba-ku, Sendai, 980-8577, Japan}
\title
  {Phase-field modeling with a neural-network Landau functional links domain-wall diversity to heterogeneous switching in hafnia}

\allowdisplaybreaks

\begin{document}

%\begin{tocentry}

%Some journals require a graphical entry for the Table of Contents.
%This should be laid out ``print ready'' so that the sizing of the

%Inside the \texttt{tocentry} environment, the font used is Helvetica
%8\,pt, as required by \emph{Journal of the American Chemical

%The surrounding frame is 9\,cm by 3.5\,cm, which is the maximum
%permitted for  \emph{Journal of the American Chemical Society}
%graphical table of content entries. The box will not resize if the
%content is too big: instead it will overflow the edge of the box.

%This box and the associated title will always be printed on a
%separate page at the end of the document.

%\end{tocentry}

\begin{abstract}
Ferroelectricity in HfO$_2$ involves coupled polar, antipolar, and tetragonal distortions, which can be accurately captured by a neural-network (NN) Landau potential trained on a large dataset of HfO$_2$ configurations. However, the Landau energy so far does not include gradient energy, limiting the description of complex multi-order parameter domain wall (DW) dynamics in phase-field modeling. Here, we extend the NN-Landau potential by incorporating multi-order-parameter gradient energy, with coefficients determined from local force balance in atomistically relaxed DW profiles. The model reproduces the mode-amplitude profiles of distinct DW types and their different polarization responses to an applied electric field. Phase-field simulations reveal the formation of multidomain structures, a reduced coercive field relative to homogeneous switching, and heterogeneous polarization reversal caused by DW propagation and blocking by other types of DWs. The switching curves are well described by the Kolmogorov--Avrami--Ishibashi model, with Avrami exponents of approximately $1.2$--$1.6$ that increase with electric field as reversed domains grow more extensively. This study connects atomistic DW structures to mesoscale domain formation and evolution, demonstrating that differences among intrinsic DW types can generate heterogeneous switching without extrinsic defects or thermally activated nucleation.
\end{abstract}
\clearpage

\section{Introduction}
HfO$_2$-based ferroelectrics have attracted considerable attention as promising materials for nonvolatile memory applications because of their compatibility with CMOS processing and their ability to retain ferroelectricity at nanometer-scale thicknesses~\cite{Ali2018,Cheema2020,Polakowski2015}. Since the first observations of ferroelectric behavior in HfO$_2$-based thin films, experimental and theoretical studies have shown that the ferroelectric response is associated with metastable polar orthorhombic phases, particularly the $Pca2_1$ phase, whose stability is strongly influenced by strain, interfaces, size effects, defects, and kinetic factors~\cite{boescke2011ferroelectricity,muller2012ferroelectricity,schroeder2022fundamentals,huan2014pathways,Sang2015,Materlik2015,Park2014_APL,he2021charged}. First-principles calculations have shown that tensile strain can induce a sequence of coupled tetragonal, antipolar, and polar distortions, and that their coupling plays a central role in stabilizing ferroelectricity~\cite{zhou2022strain,delodovici2021trilinear}. Lattice-mode analyses have further demonstrated that polarization switching requires coordinated changes of multiple modes, leading to switching paths and energy barriers that differ substantially from those of conventional single-order-parameter ferroelectrics~\cite{qi2025polarization,wu2023unconventional,hu2025mapping}.

To describe such multi-mode ferroelectricity beyond the atomistic scale, phase-field modeling provides a suitable mesoscale framework, as it describes the evolution of spatially varying order-parameter fields driven by a free-energy functional containing Landau, electrostatic, and elastic contributions~\cite{li2001phasefield,chen2008phasefield,peng2024spacer,wen2025domainwalls}. For HfO$_2$, however, this framework requires a Landau energy capable of quantitatively describing coupled tetragonal, antipolar, and polar mode amplitudes, which is beyond the practical capability of conventional polynomial expansions. In previous work, this challenge was addressed by constructing a neural-network (NN) Landau potential for HfO$_2$ trained on a large dataset of these coupled mode amplitudes and corresponding energies predicted by a machine-learning interatomic potential~\cite{tamura2026ondemand}. The resulting potential accurately captures the structural energy over the relevant multi-mode configuration space, providing a basis for multi-order-parameter phase-field simulations of polarization switching and spatially inhomogeneous structures.

A remaining key issue in mesoscale modeling of HfO$_2$ is the treatment of domain walls (DWs), which are central to ferroelectric switching and domain-pattern formation~\cite{ding2020atomicdw,choe2021topological,zhang2025mapping}. In HfO$_2$, a DW is specified not only by polarization reversal but also by reversal of the tetragonal and antipolar modes. Recent first-principles calculations have shown that the DWs exhibit distinct energies, widths, mobilities, and switching pathways depending on which order parameters reverse\cite{zhao2022symmetry,zhou2024nucleation}.  Moreover, the multi-order-parameter nature of HfO$_2$ enables DW synthesis, decomposition, and exchange reactions, so that field-driven switching can proceed through changes in the population and connectivity of several DW types rather than through the motion of a single DW species~\cite{zhou2025domainwallreactions}. To scale up these insights into Landau energy and phase-field modeling, it is necessary to incorporate gradient energy terms that distinguish different DW types and describe the spatial coupling among tetragonal, antipolar, and polar order parameters. However, determining such a multi-mode gradient energy is challenging because a general procedure for fitting its coefficients from atomistic information has not been established.

In this work, we enable phase-field modeling for DW motion in HfO$_2$, proposing a method to determine the multi-order-parameter gradient coefficients by exploiting the accurately constructed NN-Landau potential. This paper is organized as follows. 
First, we formulate an NN-Landau energy with multi-order-parameter gradient energy. Then, we present the force-balance formulation determines the gradient coefficients. We validate the fitted gradient energy by comparing phase-field-relaxed DW profiles with atomistically relaxed DW profiles. Finally, we apply the resulting phase-field model to simulate electric-field-driven DW dynamics, hysteresis behavior, and two-dimensional (2D) domain formation.
\clearpage

\section{Theory}
\subsection{Multi-order-parameter Landau--Ginzburg--Devonshire functional with gradient energy}
Figure~1(a) shows the primary displacement modes relevant to the emergence of the ferroelectric phase. Previous studies have proposed a successive phase-transition mechanism in which uniaxial strain applied to the cubic phase first induces a tetragonal phase, further strain leads to an antipolar phase, and the resulting antipolar distortion induces the polar mode responsible for ferroelectricity~\cite{zhou2022strain}. These modes are order parameters in the phase-field description. In this study, we consider position-dependent order-parameter fields, collectively denoted as $\bm{\eta}(\bm{r})=\{T_i(\bm{r}), A_{ij}(\bm{r}), P_i(\bm{r}), \epsilon_{ij}(\bm{r})\}$, where $\bm{r}$ is the position vector. $T_i$, $A_{ij}$, and $P_i$ denote the tetragonal, antipolar, and polar mode amplitudes, respectively, with $i,j=x,y,z$ and $i\neq j$ for $A_{ij}$. $\epsilon_{ij}$ denotes the strain tensor so $\epsilon_{ij}=\epsilon_{ji}$. The corresponding lattice modes are shown in Supplementary Information~S1.

When considering multi-order parameters, multiple types of DWs can be defined according to which order parameters change sign across the wall. As illustrated in Figure~1(b), seven distinct DW types are defined by the nontrivial combinations of sign reversals of $T_x$, $A_{zx}$, and $P_z$ across the DW. In this study, we consider a 2D $xy$ system with out-of-plane polarization $P_z$, where the $x$ and $y$ directions are parallel and perpendicular to the applied uniaxial strain, respectively. Following the notation of Zhou \textit{et al.}~\cite{zhou2025domainwallreactions}, each DW is denoted by $\mathrm{DW}\text{-}\alpha.X$, where $X$ denotes the set of order parameters whose signs change across the DW. 

Based on this formulation, we propose a three-dimensional Landau--Ginzburg--Devonshire energy functional for HfO$_2$ as follows:
\begin{eqnarray}
F[\bm{\eta}(\bm{r})]
&=&
\int_V
f
dV
=
\int_V
\left(
f_\mathrm{Land}
+
f_\mathrm{elec}
+
f_\mathrm{grad}
\right)
dV,
\end{eqnarray}
where $f$, $f_\mathrm{Land}$, $f_\mathrm{elec}$ and $f_\mathrm{grad}$ denote the total free-energy density, the bulk energy density, the electrostatic energy density, and the gradient energy density, respectively. $V$ denotes the entire volume of the ferroelectric material. The bulk energy density of HfO$_2$ is represented by the NN model developed to treat complex multi-order coupling in a previous study as follows~\cite{tamura2026ondemand}:
\begin{align}
f_{\mathrm{Land}}(T_i, A_{ij}, P_i, \epsilon_{ij}) = W^{(L)} \boldsymbol{h}^{(L)} + \boldsymbol{b}^{(L)},
\end{align}
where $L$ denotes the number of hidden layers in the NN, and $\boldsymbol{h}^{(l)}$ is the hidden representation at layer $l$, described as follows:
\begin{align}
\boldsymbol{h}^{(l+1)} = \sigma\!\bigl(W^{(l)} \boldsymbol{h}^{(l)} + \boldsymbol{b}^{(l)}\bigr),\quad l = 0, \dots, L-1.
\end{align}
$W^{(l)}$ and $\boldsymbol{b}^{(l)}$ are the weight matrix and bias vector of layer $l$, respectively, and $\sigma(\cdot)$ is an elementwise nonlinear activation function. The input layer $\boldsymbol{h}^{(0)}$ collects all distortion modes $T_i, A_{ij}, P_i$, and strain components $\epsilon_{ij}$ into a single input vector, that is, $\boldsymbol{h}^{(0)} = \bigl(T_i, A_{ij}, P_i, \epsilon_{ij}\bigr)$.

The electrostatic energy density is given by
\begin{equation}
\begin{aligned}
f_\mathrm{elec} = -\frac{1}{2} \varepsilon_0 \varepsilon_r(E_x^2 + E_y^2 + E_z^2) - (E_xP_{\mathrm{phys},x} + E_yP_{\mathrm{phys},y} + E_zP_{\mathrm{phys},z}),
\end{aligned}
\end{equation}
where $E_i$ denotes the components of the electric field, $\varepsilon_{0}$ and $\varepsilon_{r}$ are the vacuum permittivity and the background dielectric constant, respectively. $P_{\mathrm{phys},i}$ denotes the component of the physical polarization associated with the polar mode amplitude $P_i$ (\AA), which is estimated using a linear approximation based on the spontaneous polarization of the ferroelectric phase, i.e., ${P}_{\mathrm{phys},i} = \alpha {P_i}$, with a proportionality factor of $\alpha = \SI{1.8}{\coulomb\per\square\meter\per\angstrom}$.

The gradient energy density up to quartic order in the spatial gradients is given by
\begin{equation}
\begin{aligned}
f_{\mathrm{grad}}
&=
\frac{1}{2}g_{ab}q_aq_b
+
\frac{1}{4}h_{abcd}q_aq_bq_cq_d
\\
&\Rightarrow
\bm{q}^{\mathrm{T}}
\bm{G}
\bm{q}
+
\bm{z}^{\mathrm{T}}
\bm{H}
\bm{z},
\end{aligned}
\label{eq:fgrad_general}
\end{equation}
where $g_{ab}$ and $h_{abcd}$ are the quadratic and quartic gradient coefficient tensors, respectively, and $q_a$ denotes a spatial derivative of an order-parameter component, such as $\partial T_i/\partial x$, $\partial A_{ij}/\partial y$, or $\partial P_i/\partial z$. For $a=b$ and $c=d$, the gradient energy can be written in the matrix form shown in the second line, where $\bm{q}$ collects the first spatial derivatives and $\bm{z}$ is defined by $z_a=q_a^2$. The matrices $\bm{G}$ and $\bm{H}$ represent the quadratic and quartic gradient contributions, respectively.

The uniaxial tensile strain applied along the $x$ direction reduces the cubic symmetry to tetragonal $D_{4h}$ symmetry, with the $x$ axis as the tetragonal axis. Accordingly, we retain only the symmetry allowed gradient invariants. We further restrict the expansion to the active order parameters $T_x$, $A_{xy}$, $A_{yz}$, $A_{zx}$, and $P_z$, which primarily describe the $180^\circ$ DWs considered in this study. Because 2D domain structures in the $x$--$y$ plane with out-of-plane polarization $P_z$ are considered, only derivatives along the $x$ and $y$ directions are included. The resulting reduced gradient energy density can be explicitly written as
\begin{align}
\label{eq:fgrad}
f_{\mathrm{grad}}
&={}
g_1
\left( \frac{\partial T_x}{\partial x} \right)^2
+
g_2
\left( \frac{\partial T_x}{\partial y} \right)^2
+
g_3
\left( \frac{\partial P_z}{\partial x} \right)^2
+
\cdots
\nonumber\\
&+
h_1
\left( \frac{\partial T_x}{\partial x} \right)^4
+
h_2
\left( \frac{\partial T_x}{\partial y} \right)^4
+
h_3
\left( \frac{\partial P_z}{\partial x} \right)^4
+
\cdots
\nonumber\\
&+
h_{11}
\left\{
\left( \frac{\partial A_{xy}}{\partial x} \right)^2
\left( \frac{\partial P_z}{\partial x} \right)^2
\right\}
+
h_{12}
\left\{
\left( \frac{\partial A_{xy}}{\partial y} \right)^2
\left( \frac{\partial P_z}{\partial y} \right)^2
\right\}
+
\cdots 
\nonumber\\
&=
\sum_{l \in \mathcal{I}_2}
g_l f_l^{(2)}
+
\sum_{m \in \mathcal{I}_4}
h_m f_m^{(4)},
\end{align}
where $g_l$ and $h_m$ are the coefficients of the quadratic and quartic gradient invariants, respectively, and $f_l^{(2)}$ and $f_m^{(4)}$ denote the corresponding invariant terms. The sets $\mathcal{I}_2$ and $\mathcal{I}_4$ contain the indices of the quadratic and quartic invariants retained in the reduced gradient-energy expansion, respectively. The full expression for the gradient energy is provided in the Supplementary Information~S2.

The time evolution of $T_i$, $A_{ij}$, and $P_i$ is governed by the time-dependent Ginzburg--Landau (TDGL) equations,
\begin{equation}
\frac{\partial T_i(\bm{r}, t)}{\partial t} = -L_T \frac{\delta F}{\delta T_i(\bm{r}, t)},
\end{equation}
\begin{equation}
\frac{\partial A_{ij}(\bm{r}, t)}{\partial t} = -L_A \frac{\delta F}{\delta A_{ij}(\bm{r}, t)},
\end{equation}
\begin{equation}
\frac{\partial P_i(\bm{r}, t)}{\partial t} = -L_P \frac{\delta F}{\delta P_i(\bm{r}, t)},
\end{equation}
where $t$ represents time. $L_T$, $L_A$, and $L_P$ are the kinetic coefficients associated with the domain mobility of the tetragonal, antipolar, and polar mode amplitudes, respectively. $\frac{\delta F}{\delta T_i}$, $\frac{\delta F}{\delta A_{ij}}$, and $\frac{\delta F}{\delta P_i}$ denote the thermodynamic driving forces for the evolution of tetragonal, antipolar, and polar mode amplitudes. In this work, the strain tensor was kept fixed as a homogeneous external constraint, and only the mode amplitudes $T_i$, $A_{ij}$, and $P_i$ were evolved by the TDGL equations.
In addition to the TDGL equations, the Maxwell equation
\begin{equation}
\frac{\partial}{\partial r_i} \left( -\frac{\partial f}{\partial E_i} \right) = 0,
\end{equation}
must be satisfied simultaneously for charge-free ferroelectric materials.

\begin{figure}
  \includegraphics[width=120mm]{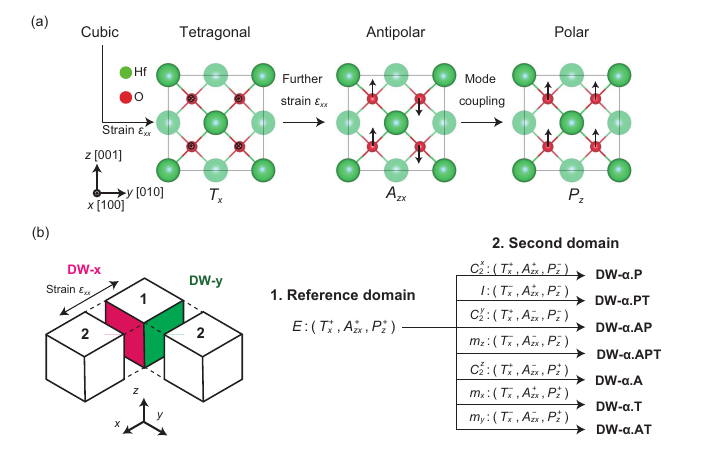}
  \caption{(a) A schematic illustration of successive phase transitions in HfO$_2$ visualized by VESTA~\cite{momma2011vesta}. The arrows indicate the displacement direction in each mode. (b) Seven distinct DW types defined by the sign reversals of $T_x$, $A_{zx}$, and $P_z$. Each DW is denoted by $\mathrm{DW}\text{-}\alpha.X$, where $X$ indicates the order parameters whose signs change across the DW and $\alpha=x,y$ specifies the DW-normal direction.}
  \label{fig:mode-coupling-dw}
\end{figure}
\clearpage 

\subsection{Determination of gradient coefficients using the force-balance equation}
Figure~2 schematically illustrates the procedure used to determine the gradient coefficients from atomistic mode-amplitude profiles of DWs, exploiting the high accuracy of the NN-Landau potential. Atomistically relaxed DW configurations correspond to locally stable states and therefore satisfy the stationarity condition of the total energy functional. Accordingly, the first variation of the total energy functional $F$ with respect to each order parameter vanishes when the extracted DW profile $\bm{\eta}^{\mathrm{DW}}(\bm{r})$ is used as input:
\begin{equation}
\left.
\frac{\delta F[\bm{\eta}]}{\delta \eta_\alpha(\bm{r})}
\right|_{\bm{\eta}=\bm{\eta}^{\mathrm{DW}}}
=\left.
\left[
\frac{\partial f_\mathrm{Land}}{\partial \eta_\alpha}
+
\frac{\partial f_\mathrm{elec}}{\partial \eta_\alpha}
-
\nabla \cdot
\left(
\frac{\partial f_\mathrm{grad}}
{\partial (\nabla \eta_\alpha)}
\right)
\right]
\right|_{\bm{\eta}=\bm{\eta}^{\mathrm{DW}}}
=0,
\label{eq:force-balance}
\end{equation}
where $\eta_\alpha(\bm{r})$ denotes an individual mode-amplitude component of the previously defined order-parameter field $\bm{\eta}(\bm{r})$, namely $T_i(\bm{r})$, $A_{ij}(\bm{r})$, or $P_i(\bm{r})$. 
In the present fitting procedure, this force-balance equation was evaluated on each unit cell in DW. The continuous field $\eta_\alpha(\bm{r})$ was represented by the discrete amplitude $\eta_{i\alpha}$ in the $i$-th unit cell.

Using Eq.~\eqref{eq:fgrad}, the discretized force-balance condition in Eq.~\eqref{eq:force-balance} can be written as
\begin{equation}
\sum_{l \in \mathcal{I}_2} A_{i\alpha,l}^{(2,s)} g_l+\sum_{m \in \mathcal{I}_4} A_{i\alpha,m}^{(4,s)} h_m=b_{i\alpha}^{(s)} ,
\end{equation}
where
\begin{equation}
A_{i\alpha,l}^{(2,s)}=\left.\left[-\nabla \cdot \left(\frac{\partial f_l^{(2)}}{\partial (\nabla \eta_\alpha)}\right)\right]\right|_{\bm{r}=\bm{r}_i,\,\bm{\eta}=\bm{\eta}^{(s)}} ,
\end{equation}
and
\begin{equation}
A_{i\alpha,m}^{(4,s)}=\left.\left[-\nabla \cdot \left(\frac{\partial f_m^{(4)}}{\partial (\nabla \eta_\alpha)}\right)\right]\right|_{\bm{r}=\bm{r}_i,\,\bm{\eta}=\bm{\eta}^{(s)}} .
\end{equation}
The right-hand side is given by the non-gradient force,
\begin{equation}
b_{i\alpha}^{(s)}=-\left.\left[\frac{\partial f_\mathrm{Land}}{\partial \eta_\alpha}+\frac{\partial f_\mathrm{elec}}{\partial \eta_\alpha}\right]\right|_{\bm{r}=\bm{r}_i,\,\bm{\eta}=\bm{\eta}^{(s)}} ,
\end{equation}
where $s$, $i$, and $\alpha$ label the DW configuration, spatial grid point, and order-parameter component, respectively.
By collecting these equations, we obtain an overdetermined linear system,
\begin{equation}
\label{eq:coefficient}
\bm{A}\bm{g}=\bm{b},
\end{equation}
where $\bm{g}=\{g_l,h_m\}$ contains both the quadratic and quartic gradient-energy coefficients.
The gradient-energy coefficients were determined by solving the following least-squares problem under positive-semidefinite constraints to ensure the stability of the fitted gradient energy:
\begin{equation}
\bm{g}=\arg\min_{\bm{g}}\left\|\bm{A}\bm{g}-\bm{b}\right\|^2,\qquad \bm{G} \succeq 0,\quad \bm{H} \succeq 0 .
\end{equation}
This procedure yields a set of gradient-energy coefficients that reproduces the local force balance of the relaxed DW profiles.

\begin{figure}[H]
  \centering
  \includegraphics[width=80mm]{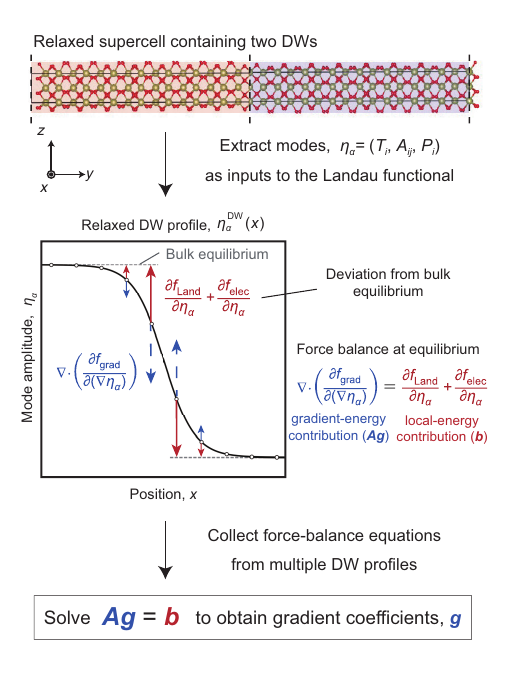}
  \caption{Schematic illustration of the procedure used to determine the gradient coefficients from relaxed domain-wall profiles based on the local force-balance condition.}
  \label{fig:force-balance}
\end{figure}
\clearpage

\section{Simulation details}
\subsection{Relaxation of DW structures and gradient-coefficient fitting}
The atomistic DW structures were constructed based on the ferroelectric-phase unit cell obtained with a 5~\% tensile strain along the $x$ direction to cubic HfO$_2$. Supercells of $16\times1\times1$ and $1\times16\times1$ unit cells were employed for DWs with normals along the $x$ and $y$ directions, respectively. For each DW type, the initial configuration was constructed by joining the reference domain and the corresponding second domain, each 8 unit cells thick along the DW-normal direction.
The resulting structures were relaxed using the universal machine-learning interatomic potential MatterSim~\cite{yang2024mattersim}, which was also employed in the previous construction of the NN-Landau potential~\cite{tamura2026ondemand}. During the relaxation, only the atomic positions were optimized, while the lattice vectors were kept fixed. Structural optimization was performed using the Broyden-Fletcher-Goldfarb-Shanno (BFGS) algorithm implemented in the Atomic Simulation Environment (ASE), and the relaxation was continued until the maximum atomic force was smaller than $0.05~\mathrm{eV}/\text{\AA}$~\cite{broyden1970convergence,fletcher1970new,goldfarb1970family,shanno1970conditioning,larsen2017atomic}. The mode-amplitude profiles were subsequently extracted from the relaxed atomic configurations using the mode-decomposition procedure described in the Supplementary Information~S3. $\mathrm{DW}\text{-}y.AT$, $\mathrm{DW}\text{-}y.PT$, $\mathrm{DW}\text{-}x.T$, and $\mathrm{DW}\text{-}x.PT$ were unstable and decomposed into other DWs during relaxation, as discussed below. They were excluded from the determination of the gradient coefficients because their decomposition products were included.

To assess the accuracy of the MatterSim relaxations, we also relaxed $\mathrm{DW}\text{-}y.AP$ and $\mathrm{DW}\text{-}y.APT$ using density functional theory (DFT) with the Vienna \mbox{\textit{Ab initio}} Simulation Package (VASP)~\cite{kresse1996efficient}. The electron--ion interactions were described using the projector augmented-wave (PAW) method~\cite{blochl1994projector,kresse1999ultrasoft}, and the Perdew--Burke--Ernzerhof (PBE) functional~\cite{perdew1996generalized} was empolyed, consistent with the functional used to pretrain MatterSim~\cite{yang2024mattersim}. The DW profiles obtained with MatterSim and DFT agree well, as shown in Fig.~S4 of the Supplementary Material.

Based on the obtained DW profiles, $\bm{b}$ in Eq.~\eqref{eq:coefficient} was evaluated from $\frac{\partial f_\mathrm{Land}}{\partial \eta_\alpha}+\frac{\partial f_\mathrm{elec}}{\partial \eta_\alpha}$, with the Landau contribution calculated by automatic differentiation of the NN-Landau potential constructed in Ref.~\citenum{tamura2026ondemand}. The matrix $\bm{Ag}$ was constructed from the contributions of the gradient-force term $\nabla \cdot \frac{\partial f_\mathrm{grad}}{\partial (\nabla \eta_\alpha)}$. The spatial gradients of the order parameters were computed using finite differences, while the divergence were evaluated using values at neighboring cell faces. Periodic boundary conditions were imposed using cyclic finite differences. The resulting constrained least-squares problem was solved using CVXPY with the CLARABEL solver~\cite{diamond2016cvxpy,agrawal2018rewriting,goulart2026clarabel}. The determined gradient coefficients are summarized in Table~S1 of the Supplementary Material.

% Structural relaxations were performed for 14 types of 1D DWs with normals along the $y$ or $x$ directions. For the $y$-direction DWs, $\mathrm{DW}\text{-}y.AT$ and $\mathrm{DW}\text{-}y.PT$ decomposed during relaxation. For the $x$-direction DWs, $\mathrm{DW}\text{-}x.T$ and $\mathrm{DW}\text{-}x.PT$ decomposed during relaxation. These decomposed structures were excluded from the determination of the gradient coefficients. The determined gradient coefficients are summarized in the Supporting Information.
% The gradient-force basis was evaluated on the unit-cell grid using a centered finite-difference scheme. The grid spacing along each direction was set equal to the corresponding lattice constant of the strained ferroelectric unit cell. The spatial gradients of the order parameters were first evaluated from the amplitudes of adjacent unit cells and assigned to the intervening cell faces. The divergence of the associated gradient force was then calculated from the difference between the quantities defined on neighboring faces. Periodic boundary conditions were implemented using cyclic finite differences.
% The resulting fitting problem was formulated as a constrained least-squares problem and solved using CVXPY with the CLARABEL solver~{\cite{diamond2016cvxpy,agrawal2018rewriting,goulart2026clarabel}}.

\subsection{Phase-field simulation of DW motions}
Phase-field simulations were performed to validate the fitted gradient-energy coefficients and to investigate the response of the DWs under an applied electric field. The time evolution of the order parameters was computed by solving the TDGL equations using an explicit forward-Euler scheme. The functional derivatives of the gradient energy were evaluated in real space using finite differences with periodic boundary conditions. The electrostatic potential was obtained by solving Maxwell's equation in Fourier space, assuming a spatially uniform relative dielectric constant of HfO$_2$, $\varepsilon_r^{\mathrm{HfO_2}}=25$. The kinetic coefficients in the TDGL equations were set to $L_T=L_A=L_P=1$, and the time step was set to $\Delta t=0.001$. The simulation was regarded as converged when the maximum change in every order parameter between successive time steps became smaller than $1.0\times10^{-5}$ \AA.
% Phase-field simulations were performed to validate the fitted gradient-energy coefficients and to investigate the response of the DWs under an applied electric field. The time evolution of the order parameters was computed by solving the time-dependent Ginzburg--Landau (TDGL) equations coupled with Maxwell's equation. `The TDGL equations were solved using a semi-implicit Fourier spectral method, and the electrostatic field was obtained using a Fourier-spectral iterative perturbation method, as described in Refs~{\cite{Chen1998CPC, Hu1998JACS,Wang2013ActaMat}}. The kinetic coefficients in the TDGL equations were set to
% $L_T=L_A=L_P=1$, and the time step was set to $\Delta t=0.001$. The relative dielectric constant of HfO$_2$, $\varepsilon_r^{\mathrm{HfO_2}}$, was set to 25. The simulation was regarded as converged when the maximum change in every order parameter between successive time steps became smaller than $1.0\times10^{-5}$ \AA.

We then investigated the response of the obtained DWs to an applied electric field using phase-field simulations. An external electric field was applied along the $z$ direction and varied linearly according to the sequence $E_z: 0 \rightarrow -15 \rightarrow 15 \rightarrow -15 \rightarrow 0~\mathrm{MV/cm}$, with a field increment of $0.15~\mathrm{MV/cm}$. At each field value, the phase-field simulation was continued until the order-parameter profile reached a converged state before proceeding to the next field step.

% 2D domain simulations were initialized from a nearly cubic-like state with small random perturbations. Random perturbations with an amplitude of $1.0\times10^{-3}$ \AA\ were added to all order-parameter fields. The grid size with \(\Delta x=\Delta y=\Delta z=0.5\,\mathrm{\AA}\) was used. In the first initialization step, a static electric field of $E_z=10~\mathrm{MV/cm}$ was applied along the $z$ direction to drive the system into the ferroelectric phase. After the ferroelectric domain structure was stabilized, the external electric field was removed, and the resulting relaxed structure was used as the initial state for subsequent domain-evolution simulations.
\clearpage

\section{Results}
\subsection{DW profiles and validation of the gradient energy}
Figure~3 compares the mode-amplitude profiles of the $y$-direction DWs obtained by structural relaxation using MatterSim with those obtained using the phase-field method. 
$\mathrm{DW}\text{-}y.APT$ and $\mathrm{DW}\text{-}y.AP$ correspond to the previously reported complex- and simple-type DWs from first priciples, respectively~\cite{zhou2024nucleation}. $\mathrm{DW}\text{-}y.APT$ is the most stable $180^\circ$ DW, and first-principles calculations have shown its sharp $P_z$ profile. In contrast, $\mathrm{DW}\text{-}y.AP$ exhibits a smoothly broadened $P_z$ profile. These trends are also reproduced by the MatterSim structural relaxations and phase-field simulations. 
Furthermore, the activation energies for the DW decomposition reactions $\mathrm{DW}\text{-}y.AT \rightarrow \mathrm{DW}\text{-}y.P + \mathrm{DW}\text{-}y.APT$ and $\mathrm{DW}\text{-}y.PT \rightarrow \mathrm{DW}\text{-}y.A + \mathrm{DW}\text{-}y.APT$ have been reported to be absent or very small~\cite{zhou2025domainwallreactions}, and the profiles obtained using MatterSim capture these decomposition tendencies. Although the decomposition is not observed in this phase-field simulation, it occurs upon introducing small initial perturbations (Fig.~S5), suggesting that the phase-field model also captures these tendencies.
% Furthermore, for $\mathrm{DW}\text{-}y.AT$ and $\mathrm{DW}\text{-}y.PT$, the activation energies for DW decomposition have been reported to be absent or very small, and the decomposed structures obtained in the present work are consistent with those reported previously~\cite{zhou2025domainwallreactions}. Although these two DWs were not directly used in the fitting procedure, the constructed gradient coefficients also capture their tendency toward decomposition. 
These result indicate that the present fitting procedure provides a gradient-energy description capable of capturing a wide range of DW profiles in HfO$_2$ involving multiple coupled order parameters. Similar agreement is found for the $x$-direction DWs, as shown in the Supplementary Information~S4.

\begin{figure}
  \centering
  \includegraphics[width=120mm]{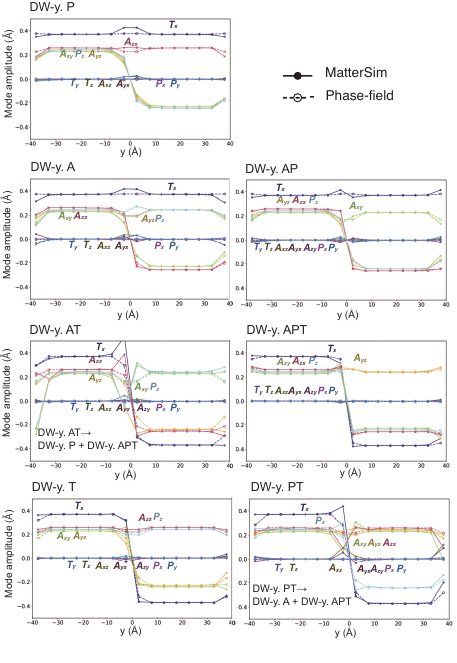}
  \caption{Mode-amplitude profiles for the $y$-direction DWs. Solid lines represent the profiles extracted from the MatterSim-relaxed structures, whereas dashed lines represent the profiles obtained from the phase-field simulations.
}
  \label{fig:dw-profiles}
\end{figure}
\clearpage

\subsection{Hysteresis loops of various $y$-direction DWs}
We first investigated the switching behavior of the $y$-normal DWs, which were examined in previous studies~\cite{zhou2025domainwallreactions}. Figure~4 shows the corresponding hysteresis loops, which can be broadly classified into four types according to their switching mechanisms. 

The first type includes the $\mathrm{DW}\text{-}y.P$ and monodomain systems (Fig. 4(a)). $\mathrm{DW}\text{-}y.P$ began to propagate at a relatively low electric field of approximately $5~\mathrm{MV/cm}$ and eventually disappeared, producing a monodomain state. Subsequent switching therefore occurred through homogeneous polarization reversal, yielding the same hysteresis loop as that of the monodomain system.

The second type includes $\mathrm{DW}\text{-}y.A$ and $\mathrm{DW}\text{-}y.AP$ (Fig. 4(b)). In the presence of $\mathrm{DW}\text{-}y.A$, polarization reversal initiated at the DW, and the resulting $\mathrm{DW}\text{-}y.P$ propagated, leading to a lower coercive field than in the monodomain system. This indicates that $\mathrm{DW}\text{-}y.A$ acts as a preferential site for polarization reversal and a source of $\mathrm{DW}\text{-}y.P$, thereby facilitating switching. $\mathrm{DW}\text{-}y.AP$ did not propagate directly; instead, reversal of the $P$ mode initiated at the DW and propagated, resulting in the formation of $\mathrm{DW}\text{-}y.A$. The subsequent hysteresis behavior therefore became identical to that of $\mathrm{DW}\text{-}y.A$. 

The third type includes $\mathrm{DW}\text{-}y.AT$ and $\mathrm{DW}\text{-}y.APT$, which exhibit characteristic two-step switching behavior (Fig. 4(c)). For $\mathrm{DW}\text{-}y.AT$, reversal of the $P$ mode at the interface induced the decomposition
$\mathrm{DW}\text{-}y.AT \rightarrow \mathrm{DW}\text{-}y.APT + \mathrm{DW}\text{-}y.P$,
consistent with a previously reported DW decomposition pathway~\cite{zhou2025domainwallreactions}. The resulting $\mathrm{DW}\text{-}y.P$ propagated at a relatively low electric field, producing the first switching step, whereas the remaining $\mathrm{DW}\text{-}y.APT$ required a much larger field to switch, producing the second step. Thus, the two-step behavior originates from the formation of $\mathrm{DW}\text{-}y.P$ and $\mathrm{DW}\text{-}y.APT$, which respond differently to the applied electric field. For $\mathrm{DW}\text{-}y.APT$, reversal of the $P$ mode transformed the DW into $\mathrm{DW}\text{-}y.AT$, leading to the same hysteresis loop.

The fourth type includes $\mathrm{DW}\text{-}y.T$ and $\mathrm{DW}\text{-}y.PT$. Unlike $\mathrm{DW}\text{-}y.A$, $\mathrm{DW}\text{-}y.T$ caused little reduction in the coercive field, and its switching behavior remained close to that of the monodomain system. For $\mathrm{DW}\text{-}y.PT$, reversal of the $P$ mode transformed the DW into $\mathrm{DW}\text{-}y.T$, resulting in identical hysteresis loops for the two DW types. 

These results show that the switching pathway and coercive-field response depend strongly on the type of pre-existing DW, consistent with the markedly different DW motion barriers reported by Yang \textit{et al.}~\cite{yang2025theoretical}. We observed similar trends for $x$-normal DWs, although $\mathrm{DW}\text{-}x.AP$ can propagate and $\mathrm{DW}\text{-}x.AT$ exhibits monodomain-like switching (Supplementary Information~S4).

\begin{figure}
  \centering
  \includegraphics[width=100mm]{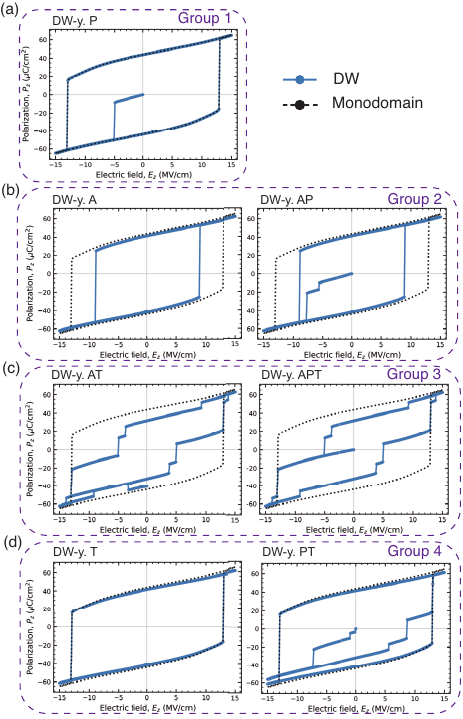}
  \caption{Hysteresis loops for various $y$-direction DWs. The black dashed curve represents homogeneous switching in a monodomain.
}
  \label{fig:dw-hysteresis}
\end{figure}
\clearpage

\subsection{2D phase-field simulation for multidomain formation}
We next performed 2D phase-field simulations to investigate domain formation and polarization switching behavior in systems containing multiple DWs. The model was defined in the $x$--$y$ plane with out-of-plane polarization along the $z$ direction. Based on the one-dimensional (1D) DW calculations, only $T_x$, $A_{xy}$, $A_{yz}$, $A_{zx}$, and $P_z$, whose amplitudes remained appreciable across the DWs, were evolved, while all the other modes were fixed to zero.
The simulation domain was $32~\mathrm{nm}\times32~\mathrm{nm}$ with a grid spacing of $0.5~\mathrm{nm}$ and periodic boundary conditions, under a 5~\% tensile strain along the $x$ direction. Each direction corresponds to approximately 64 unit cells. Starting from the cubic phase with random perturbations of $1\times10^{-5}~\mathrm{\mathring{A}}$, the system was relaxed without applying the convergence criterion during the first 1000 time steps. The relaxed structure was then poled at $-15~\mathrm{MV/cm}$, followed by removal of the field and further relaxation.

Figure~5(a) shows the relaxed multidomain structure after poling at $-15~\mathrm{MV/cm}$ and subsequent removal of the electric field. The domain structure was color-coded according to the eight equivalent domain states defined by the combinations of the signs of the $T_x$, $A_{zx}$, and $P_z$ modes. Relaxation from the random initial state produced a complex multidomain structure that cannot be fully captured by using only the polar mode as the order parameter~\cite{wen2026dual,liu2024crystallization,wen2025domainwalls,lai2021transition}. In addition, each DW type was identified by comparing neighboring domain states, and its concentration was calculated as the fraction of the total number of nearest-neighbor grid boundaries, $N_k^{\mathrm{DW}}/N_{\mathrm{total}}$, where $N_k^{\mathrm{DW}}$ and $N_{\mathrm{total}}$ are the numbers of boundaries of type $k$ and the total number of grid boundaries, respectively. We found that among the DWs, $\mathrm{DW}.APT$ exhibited the highest concentration. This tendency is consistent with the relatively high stability of $\mathrm{DW}\text{-}y.APT$ found in the 1D calculations and previous research~\cite{zhou2024nucleation}. Moreover, $\mathrm{DW}.P$ and $\mathrm{DW}.AP$ remained even after poling. Since these DWs involve reversal of the $P_z$ mode, this result indicates that local regions with reversed polarization can persist even after strong poling. 
This is also consistent with experimental observations of incomplete domain switching~\cite{buyantogtokh2026nucleation}.

We then calculated the polarization hysteresis loop of this multidomain structure under an applied electric field, as shown in Fig.~5(b). Because several DW types coexist, the loop should reflect the spatially averaged response arising from their combined switching behavior. The coercive field was approximately $5~\mathrm{MV/cm}$, significantly lower than that for homogeneous switching in the monodomain system. Furthermore, the multidomain structure resulted in a more gradual polarization reversal over a wide range of electric fields, leaving a finite separation between the ascending ($5 \rightarrow 15$ MV/cm) and descending ($15 \rightarrow 5$ MV/cm) paths.

Motivated by experimental reports of field-dependent polarization switching, we investigated the switching kinetics of our model~\cite{buragohain2022switching}. Figure~5(c) shows the switched fraction under different electric fields, fitted using the Kolmogorov--Avrami--Ishibashi (KAI) expression~\cite{ishibashi1971note}:
\begin{equation}
X(t)=A\left\{1-\exp\left[-\left(\frac{t}{t_0}\right)^n\right]\right\},
\label{eq:kai_switching}
\end{equation}
where $X(t)$ is the switched fraction, $A$ is the final switched fraction, $t_0$ is the characteristic switching time, and $n$ is the Avrami exponent. 
The KAI expression reproduced the switching curves well, yielding $n \approx 1.2$--$1.6$, which increased with electric field. Our refitting of the experimental switching curves showed a similar trend~\cite{buragohain2022switching}, yielding $n \approx 0.4$--$1.8$, with $n<1$ at low fields suggesting a deviation from KAI behavior toward nucleation-limited switching (NLS)~\cite{tagantsev2002non}, i.e., from switching dominated by domain growth to switching governed by a distribution of local nucleation times. Although no clear deviation from KAI behavior in our simulations, $n$ decreased to approximately 1.2 at low fields, suggesting a tendency toward NLS-like switching behavior. In our simulations, however, continuous thermally activated nucleation was not introduced, and switching proceeded mainly through the propagation of pre-existing DWs.

To clarify the microscopic origins of the low $n$ and its field dependence, we investigated the domain structures during switching. Fig.~6 shows the time evolution of DW concentrations and domain structures at $6$ and $14~\mathrm{MV/cm}$.
At $6~\mathrm{MV/cm}$, the concentrations of $\mathrm{DW}.P$ and $\mathrm{DW}.AP$ increased immediately after field application, while that of $\mathrm{DW}.A$ decreased. These changes suggest the initiation of polarization reversal at $\mathrm{DW}.A$ even at low electric fields, consistent with the preceding 1D DW simulations (Fig.4(b)). The corresponding domain structures show that switching proceeded mainly through the propagation of pre-existing $\mathrm{DW}.P$. The $\mathrm{DW}.AP$ segments formed at $\mathrm{DW}.A$ showed little propagation and rather hindered the motion of $\mathrm{DW}.P$. The immobile $\mathrm{DW}.APT$ segments also blocked $\mathrm{DW}.P$ propagation.

At $14~\mathrm{MV/cm}$, a similar initial decrease in $\mathrm{DW}.A$ and increase in $\mathrm{DW}.AP$ were observed, accompanied by a pronounced increase in $\mathrm{DW}.P$. On the other hand, toward the end of switching, the concentration of $\mathrm{DW}.APT$ decreased, while that of $\mathrm{DW}.AT$ increased, which is different from the evolution under $6~\mathrm{MV/cm}$. The domain structures reveal that extensive polarization reversal proceeds from both pre-existing $\mathrm{DW}.P$ and $\mathrm{DW}.P$ originating from $\mathrm{DW}.A$, consistent with the pronounced increase in $\mathrm{DW}.P$ concentration and fast switching. Although $\mathrm{DW}.APT$ remained immobile, its interaction with propagating $\mathrm{DW}.P$ converted it into $\mathrm{DW}.AT$, consistent with the observed concentration changes. On the other hand, some $\mathrm{DW}.APT$ are still persist and block DW propagation.

These results indicate that the role of $\mathrm{DW}.A$ in polarization switching depends on the magnitude of applied electric field. At low fields, they hinder the propagation of pre-existing $\mathrm{DW}.P$, whereas at higher fields, $\mathrm{DW}.A$ generate $\mathrm{DW}.P$, promoting more extensive polarization switching. This partial relief of propagation constraints at higher fields is consistent with the increase in the effective Avrami exponent with electric field. In contrast, some $\mathrm{DW}.APT$ remain immobile even at high fields, preventing uniform growth of pre-existing reversed domains. This partly accounts for the fact that the fitted exponents cannot reach $n=2$ even at high electric fields, expected for ideal 2D growth. These results suggest that heterogeneous polarization switching, leading to NLS-like macroscopic kinetics, can arise from DW-type-dependent mobilities and interactions without explicitly introducing thermally activated nucleation or extrinsic defects. 

\begin{figure}
  \centering
  \includegraphics[width=80mm]{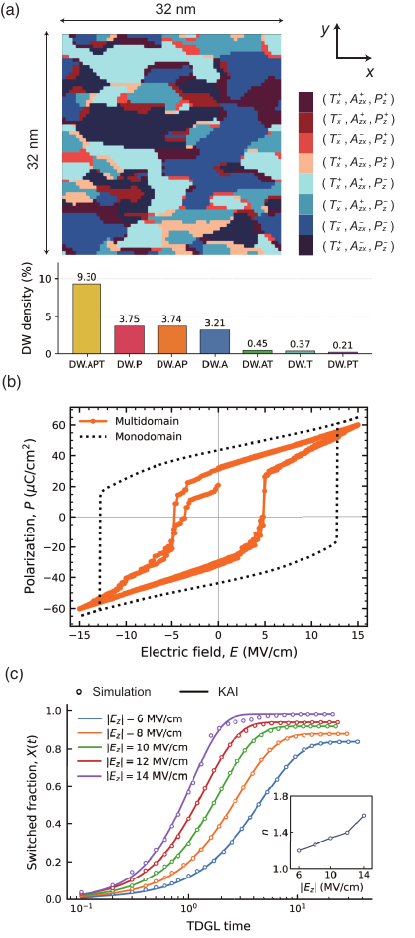}
  \caption{(a) Relaxed multidomain structure after poling along the $z$ direction, together with the concentration of each DW type. The colors indicate the eight equivalent domain states defined by the signs of the $T_x$, $A_{zx}$, and $P_z$ modes. The DW concentration was evaluated as the fraction of each DW type relative to the total number of nearest-neighbor grid boundaries. (b) Hysteresis loop calculated from the multidomain structure. The monodomain hysteresis loop is also shown for comparison. (c) Switched fraction and KAI fits at different electric fields, and fitted Avrami exponent $n$. TDGL time is the number of integration steps after field application multiplied by $\Delta t=0.001$. The switched fraction $X(t)$ is defined as the fraction of grid points between those initially polarized opposite to the applied field and those aligned with the field at time $t$.}
\end{figure}

\begin{figure}
  \centering
  \includegraphics[width=90mm]{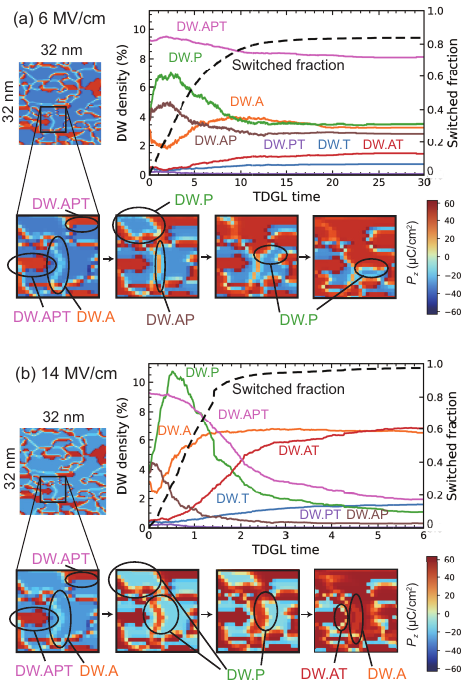}
  \caption{Time evolution of the DW concentrations and domain structures under applied fields of (a) $6$ and (b) $14~\mathrm{MV/cm}$. Colored solid curves show the concentrations of individual DW types (left axis), and black dashed curves show the switched fraction (right axis), as defined in Fig.~5. Snapshots progress in time from left to right, with enlarged views of the boxed regions. The colors represent the polarization along the $z$ direction.}
\end{figure}
\clearpage

\section{Discussion}
We established a multi-order-parameter phase-field model of HfO$_2$ by determining gradient energy coefficients from atomistic DW profiles. The significance of this techniques is summarized as follows: Recent \textit{in situ} electron holography experiments on HfO$_2$-based ferroelectric devices have directly visualized the lateral growth of reversed domains under increasing applied bias~\cite{zhang2025mapping}, highlighting the importance of DW propagation in systems where macroscopic polarization switching is commonly described by the NLS model. Our simulations complement these observations by showing that differences in the propagation behavior and interactions of intrinsic DW types can give rise to heterogeneous domain growth and NLS-like macroscopic switching kinetics. This illustrates that our framework enables simulations at experimentally relevant scales without experiments, providing insights into the mesoscopic mechanisms of ferroelectricity in HfO$_2$ that are difficult to obtain from experiments alone.

Nevertheless, limitations remain to be addressed in future work: (1) The present model has not been validated for $90^\circ$ DWs or head-to-head and tail-to-tail charged $180^\circ$ DWs. These configurations may affect switching behavior: $90^\circ$ DWs can facilitate nucleation while impeding $180^\circ$ DW propagation, whereas the formation of high-energy charged walls at nucleus edges can hinder nucleation-mediated DW motion~\cite{zheng2023direct90dw,wen2026dual,zhou2024nucleation}. (2) The present simulations are athermal and do not account for thermally activated nucleation or DW motion. Incorporating finite-temperature effects is necessary to investigate temperature-dependent switching kinetics~\cite{zhou2015fieldtemperature}. (3) Extrinsic heterogeneity arising from defects, grain boundaries, and dopant distributions is not considered. These factors may introduce additional DW pinning and variations in local switching times, and their inclusion would enable more quantitative comparisons with experimental switching kinetics.
\clearpage

\section{Conclusion}
In this study, we developed a multi-order-parameter phase-field model of HfO$_2$ by combining a neural-network Landau potential with gradient energy whose coefficients were determined from local force balance in atomistically relaxed DW structures. The model reproduced the mode-amplitude profiles of distinct DW types and captured DW decomposition and the resulting differences in hysteresis loops. 2D phase-field simulations showed the formation of multidomain structures, a reduced coercive field relative to homogeneous switching, and heterogeneous polarization reversal governed by DW propagation and blocking. The switching curves were well described by the KAI model, with Avrami exponents of approximately $1.2$--$1.6$ that increased with electric field, reflecting that DW blocking was partially relieved. This work establishes a new framework for investigating the mesoscale behavior of multi-order-parameter ferroelectrics and demonstrates that differences among intrinsic DW types can produce heterogeneous switching even without explicitly introducing extrinsic defects or thermally activated nucleation. 
\clearpage 

\bibliography{hfo2_dw_references}

\end{document}

\maketitle
\clearpage
\section{S1. Phonon modes to describe structural distortion}
The phase transition from the cubic to the orthorhombic phase in HfO$_2$ can be fully described in terms of eight phonon modes. In this study, we focus on the three modes that have been identified as particularly important in previous work~\cite{zhou2022strain}, namely the tetragonal ($T$) mode, the antipolar ($A$) mode, and the polar ($P$) mode, and define their components along the $x$, $y$, and $z$ directions. The resulting mode definitions are shown in Fig.~S1.

% \begin{figure}
%   \centering
%   \includegraphics{./figure/260511_modes.pdf}
%   \caption{A schematic illustration of the $T_i$, $A_{ij}$, and $P_i$ modes and the corresponding atomic displacement patterns.}
%   \label{fig:nvttime}
% \end{figure}
% \clearpage

\setcounter{figure}{0}
\renewcommand{\thefigure}{S\arabic{figure}}
\begin{figure}
  \centering
  \includegraphics[width=160mm]{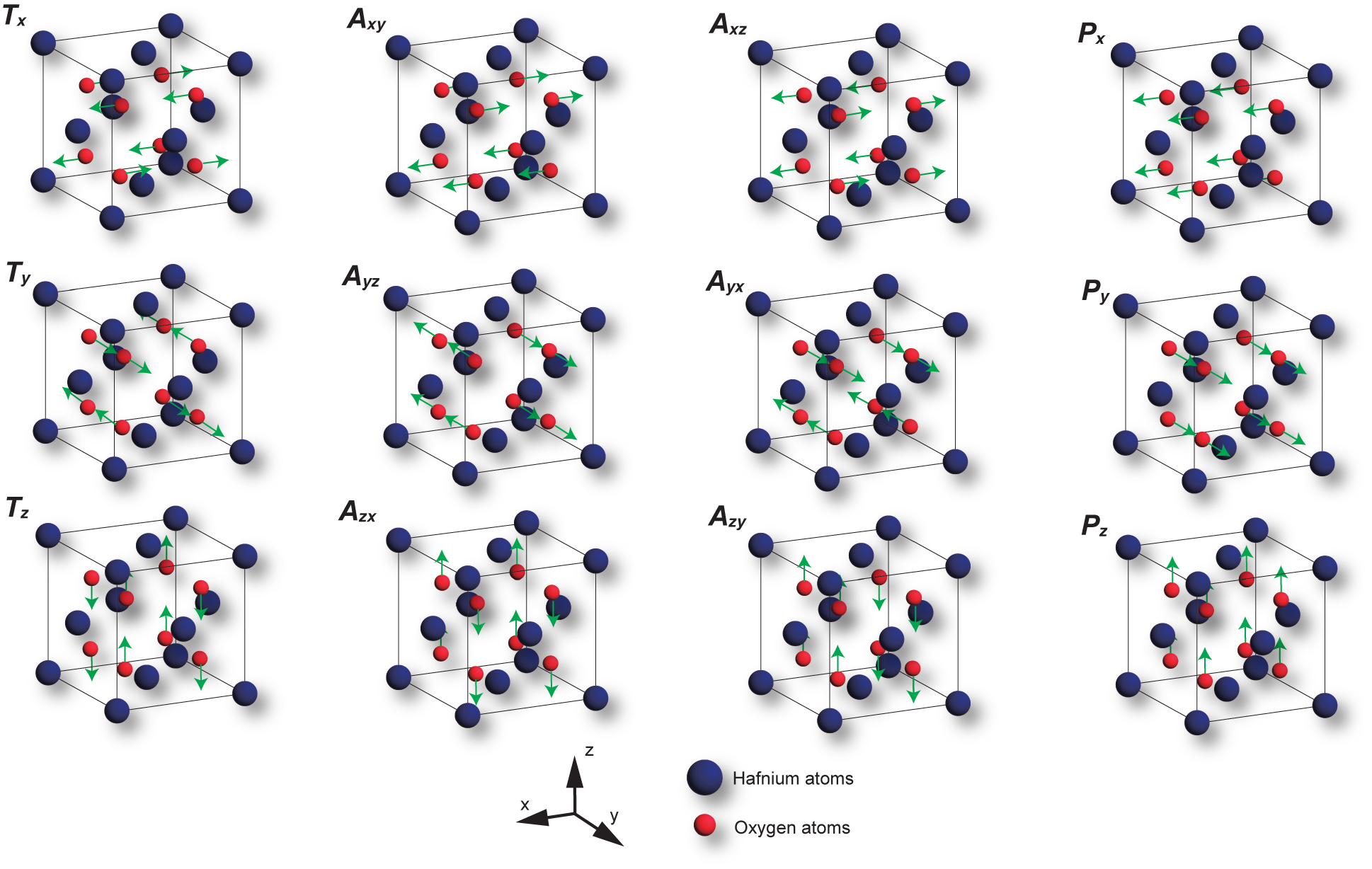}
  \caption{A schematic illustration of the $T_i$, $A_{ij}$, and $P_i$ modes and the corresponding atomic displacement patterns.}
  \label{fig:nvttime}
\end{figure}
\clearpage

\section{S2. Gradient energy density and fitted coefficients}
The gradient energy density for the two-dimensional model is given by
\begingroup
\setstretch{1}
\setlength{\jot}{2pt}
\begin{align*}
f_{\mathrm{grad}}
&={} g_1 \left( \frac{\partial T_x}{\partial x} \right)^2
+ g_2 \left( \frac{\partial T_x}{\partial y} \right)^2
+ g_3 \left( \frac{\partial P_z}{\partial x} \right)^2
+ g_4 \left( \frac{\partial P_z}{\partial y} \right)^2
\\
&+ g_5 \left( \frac{\partial A_{xy}}{\partial x} \right)^2
+ g_6 \left( \frac{\partial A_{xy}}{\partial y} \right)^2
+ g_7 \left( \frac{\partial A_{yz}}{\partial x} \right)^2
+ g_8 \left( \frac{\partial A_{yz}}{\partial y} \right)^2
\\
&+ g_9 \left( \frac{\partial A_{zx}}{\partial x} \right)^2
+ g_{10} \left( \frac{\partial A_{zx}}{\partial y} \right)^2
+ h_1 \left( \frac{\partial T_x}{\partial x} \right)^4
+ h_2 \left( \frac{\partial T_x}{\partial y} \right)^4
\\
&+ h_3 \left( \frac{\partial P_z}{\partial x} \right)^4
+ h_4 \left( \frac{\partial P_z}{\partial y} \right)^4
+ h_5 \left( \frac{\partial A_{xy}}{\partial x} \right)^4
+ h_6 \left( \frac{\partial A_{xy}}{\partial y} \right)^4
\\
&+ h_7 \left( \frac{\partial A_{yz}}{\partial x} \right)^4
+ h_8 \left( \frac{\partial A_{yz}}{\partial y} \right)^4
+ h_9 \left( \frac{\partial A_{zx}}{\partial x} \right)^4
+ h_{10} \left( \frac{\partial A_{zx}}{\partial y} \right)^4
\\
&+ h_{11} \left\{
  \left( \frac{\partial A_{xy}}{\partial x} \right)^2
  \left( \frac{\partial P_z}{\partial x} \right)^2
\right\}
+ h_{12} \left\{
  \left( \frac{\partial A_{xy}}{\partial y} \right)^2
  \left( \frac{\partial P_z}{\partial y} \right)^2
\right\}
\\
&+ h_{13} \left\{
  \left( \frac{\partial A_{yz}}{\partial x} \right)^2
  \left( \frac{\partial P_z}{\partial x} \right)^2
\right\}
+ h_{14} \left\{
  \left( \frac{\partial A_{yz}}{\partial y} \right)^2
  \left( \frac{\partial P_z}{\partial y} \right)^2
\right\}
\\
&+ h_{15} \left\{
  \left( \frac{\partial A_{zx}}{\partial x} \right)^2
  \left( \frac{\partial P_z}{\partial x} \right)^2
\right\}
+ h_{16} \left\{
  \left( \frac{\partial A_{zx}}{\partial y} \right)^2
  \left( \frac{\partial P_z}{\partial y} \right)^2
\right\}
\\
&+ h_{17} \left\{
  \left( \frac{\partial A_{xy}}{\partial x} \right)^2
  \left( \frac{\partial A_{yz}}{\partial x} \right)^2
\right\}
+ h_{18} \left\{
  \left( \frac{\partial A_{xy}}{\partial y} \right)^2
  \left( \frac{\partial A_{yz}}{\partial y} \right)^2
\right\}
\\
&+ h_{19} \left\{
  \left( \frac{\partial A_{xy}}{\partial x} \right)^2
  \left( \frac{\partial A_{zx}}{\partial x} \right)^2
\right\}
+ h_{20} \left\{
  \left( \frac{\partial A_{xy}}{\partial y} \right)^2
  \left( \frac{\partial A_{zx}}{\partial y} \right)^2
\right\}
\\
&+ h_{21} \left\{
  \left( \frac{\partial A_{yz}}{\partial x} \right)^2
  \left( \frac{\partial A_{zx}}{\partial x} \right)^2
\right\}
+ h_{22} \left\{
  \left( \frac{\partial A_{yz}}{\partial y} \right)^2
  \left( \frac{\partial A_{zx}}{\partial y} \right)^2
\right\}
\\
&+ h_{23} \left\{
  \left( \frac{\partial T_x}{\partial x} \right)^2
  \left( \frac{\partial P_z}{\partial x} \right)^2
\right\}
+ h_{24} \left\{
  \left( \frac{\partial T_x}{\partial y} \right)^2
  \left( \frac{\partial P_z}{\partial y} \right)^2
\right\}
\\
&+ h_{25} \left\{
  \left( \frac{\partial T_x}{\partial x} \right)^2
  \left( \frac{\partial A_{xy}}{\partial x} \right)^2
\right\}
+ h_{26} \left\{
  \left( \frac{\partial T_x}{\partial y} \right)^2
  \left( \frac{\partial A_{xy}}{\partial y} \right)^2
\right\}
\\
&+ h_{27} \left\{
  \left( \frac{\partial T_x}{\partial x} \right)^2
  \left( \frac{\partial A_{yz}}{\partial x} \right)^2
\right\}
+ h_{28} \left\{
  \left( \frac{\partial T_x}{\partial y} \right)^2
  \left( \frac{\partial A_{yz}}{\partial y} \right)^2
\right\}
\\
&+ h_{29} \left\{
  \left( \frac{\partial T_x}{\partial x} \right)^2
  \left( \frac{\partial A_{zx}}{\partial x} \right)^2
\right\}
+ h_{30} \left\{
  \left( \frac{\partial T_x}{\partial y} \right)^2
  \left( \frac{\partial A_{zx}}{\partial y} \right)^2
\right\},
\end{align*}
\endgroup
where $g_l$ and $h_m$ are the coefficients of the quadratic and quartic gradient invariants, respectively.
The fitted coefficients are summarized in Table~\ref{tab:gradient_coefficients}. 

\begin{table}[htbp]
  \centering
  \small
  \renewcommand{\thetable}{S\arabic{table}}
  \sisetup{round-mode=figures, round-precision=10, round-pad=true, group-digits=integer}
  \caption{Fitted quadratic and quartic gradient-energy coefficients.}
  \label{tab:gradient_coefficients}
  \begin{tabular}{@{}l S[table-format=1.3e-1, round-precision=4]
    @{\hspace{1.5em}} l S[table-format=-5.7]
    @{\hspace{1.5em}} l S[table-format=-5.7]
    @{\hspace{1.5em}} l S[table-format=-5.7]@{}}
    \toprule
    \multicolumn{2}{c}{Quadratic} & \multicolumn{6}{c}{Quartic} \\
    \cmidrule(lr){1-2}\cmidrule(l){3-8}
    $g_1$ & 1.2306690514171263e-07 & $h_1$ & 15573.850161459704
      & $h_{11}$ & -17277.556213647294 & $h_{21}$ & -11423.032246901254 \\
    $g_2$ & 2.9711468773900634e-07 & $h_2$ & 2407.830894223839
      & $h_{12}$ & -4917.788107191245 & $h_{22}$ & -2644.689403028858 \\
    $g_3$ & 2.8588569326377974e-07 & $h_3$ & 5717.962155684865
      & $h_{13}$ & -7136.847686619355 & $h_{23}$ & -7187.476525575503 \\
    $g_4$ & 4.457372611888475e-07 & $h_4$ & 1150.1371325249656
      & $h_{14}$ & -300.5801351155179 & $h_{24}$ & 2972.197389676592 \\
    $g_5$ & 5.071570903833367e-07 & $h_5$ & 40089.251905800455
      & $h_{15}$ & 8115.97460149505 & $h_{25}$ & -18071.859169541167 \\
    $g_6$ & 5.142229512248877e-07 & $h_6$ & 5898.291294292041
      & $h_{16}$ & -805.1656921058753 & $h_{26}$ & -7472.805624231819 \\
    $g_7$ & 3.361114139287176e-07 & $h_7$ & 5710.184851679017
      & $h_{17}$ & 24767.340180954026 & $h_{27}$ & 3115.444502241488 \\
    $g_8$ & 6.783626458628371e-07 & $h_8$ & 9152.755858381013
      & $h_{18}$ & -4197.991467820971 & $h_{28}$ & 3832.339334924164 \\
    $g_9$ & 1.3771821854617467e-07 & $h_9$ & 7821.934245600962
      & $h_{19}$ & -14724.028483492513 & $h_{29}$ & -14222.770104961788 \\
    $g_{10}$ & 2.0546346949377816e-06 & $h_{10}$ & 347.9090409440851
      & $h_{20}$ & 2450.106722271241 & $h_{30}$ & -1675.7700679520424 \\
    \bottomrule
  \end{tabular}
\end{table}
\clearpage

\section{S3. Construction and mode decomposition of domain-wall structures}
To obtain the order-parameter profiles from the relaxed atomic structures, the atomic displacement vector in each unit cell was decomposed into the displacement-mode basis defined with respect to the reference cubic structure. The displacement vector is expressed as
\begin{equation}
\bm{u} \approx \bm{Q}\bm{x},
\end{equation}
where $\bm{u}\in\mathbb{R}^{3N}$ is the atomic displacement vector of a unit cell, $\bm{Q}\in\mathbb{R}^{3N\times m}$ is the matrix whose columns contain the displacement patterns of the $m$ modes, and $\bm{x}\in\mathbb{R}^{m}$ is the corresponding vector of mode amplitudes. Before the decomposition, the average atomic displacement was subtracted from $\bm{u}$ to remove the uniform translational component.
The mode amplitudes were determined by the least-squares projection
\begin{equation}
\bm{x}
=
\underset{\bm{x}}{\operatorname{argmin}}
\left\|
\bm{u}-\bm{Q}\bm{x}
\right\|^2 .
\end{equation}
Applying this decomposition to each unit cell yields the spatially resolved mode-amplitude profiles across the DW.
\clearpage

\section{S4. $x$--direction domain wall profiles and hysteresis loops}
Figure~S2 shows the profiles of $x$--direction DWs obtained from structural relaxation using MatterSim~\cite{yang2024mattersim} and from phase-field simulations. As in the case of $y$--direction DWs, the two sets of profiles are generally in good agreement. However, for $\mathrm{DW}\text{-}x.T$ and $\mathrm{DW}\text{-}x.PT$, the initial DW configurations are not preserved upon structural relaxation, and the phase-field model reproduces their profiles less accurately than those of the other DWs. Nevertheless, since these DWs are rarely observed in the two-dimensional simulation shown in Fig. 5(a) of the main text, the limited accuracy in reproducing these DWs is expected to have little impact on the main conclusions of this study.

Figure~S3 shows the hysteresis loops obtained for various $x$-normal DWs. (1) The propagation of $\mathrm{DW}\text{-}x.P$ at low electric fields, leading to a monodomain state after polarization reversal, the reduction in the coercive field due to the initiation of polarization reversal at $\mathrm{DW}\text{-}x.A$, and the low mobility of $\mathrm{DW}\text{-}x.APT$ are consistent with the results obtained for $y$-normal DWs.
(2) However, unlike $\mathrm{DW}\text{-}y.AP$, $\mathrm{DW}\text{-}x.AP$ itself propagates with the reversal of the A mode, eventually leading to a monodomain state. As shown in Fig.~S2, the profile of the A mode ($A_{zx}$) across $\mathrm{DW}\text{-}x.AP$ is more diffuse than that across $\mathrm{DW}\text{-}y.AP$, suggesting that polarization switching accompanied by the reversal of the A mode may occur more readily. (3) Furthermore, unlike $\mathrm{DW}\text{-}y.AT$, $\mathrm{DW}\text{-}x.AT$ exhibits monodomain-like behavior without decomposition.
(4) Hysteresis loops were also calculated for $\mathrm{DW}\text{-}x.T$ and $\mathrm{DW}\text{-}x.PT$, whose initial configurations were not preserved upon structural relaxation, as described above. However, these DWs constitute only a negligible fraction of the DWs in the two-dimensional simulation.
\renewcommand{\thefigure}{S\arabic{figure}}
\begin{figure}
  \centering
  \includegraphics[width=120mm]{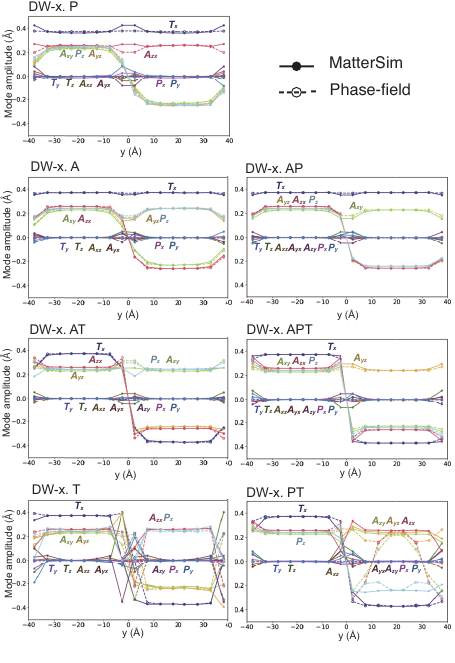}
  \caption{Mode-amplitude profiles for the $x$-direction DWs. Solid lines represent the profiles extracted from the MatterSim-relaxed structures, whereas dashed lines represent the profiles obtained from the phase-field simulations.}
\end{figure}

\renewcommand{\thefigure}{S\arabic{figure}}
\begin{figure}
  \centering
  \includegraphics[width=100mm]{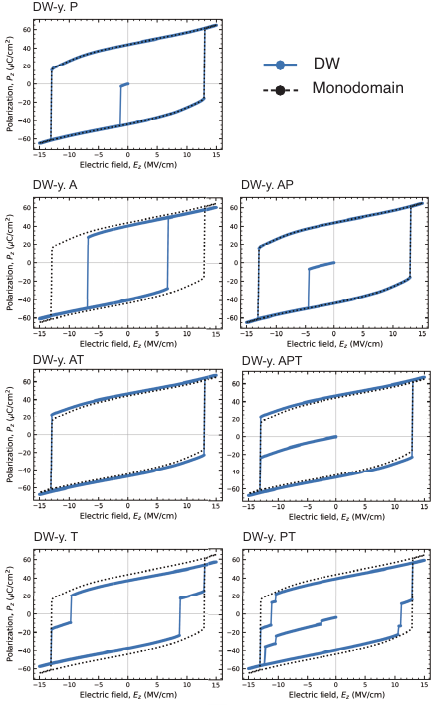}
  \caption{Hysteresis loops for various $x$-direction DWs. The black dashed curve represents homogeneous switching in a monodomain.}
\end{figure}
\clearpage

\renewcommand{\thefigure}{S\arabic{figure}}
\begin{figure}
  \centering
  \includegraphics[width=140mm]{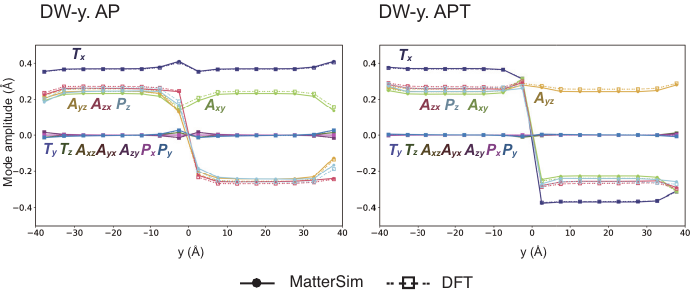}
  \caption{Mode-amplitude profiles of $\mathrm{DW}\text{-}y.AP$ and $\mathrm{DW}\text{-}y.APT$ in HfO$_2$ supercells relaxed with the pretrained MatterSim potential (solid lines) and with density functional theory (DFT) using VASP (dashed lines)~\cite{kresse1996efficient}. The profiles agree closely for both wall types.}
\end{figure}
\clearpage 

\renewcommand{\thefigure}{S\arabic{figure}}
\begin{figure}
  \centering
  \includegraphics[width=140mm]{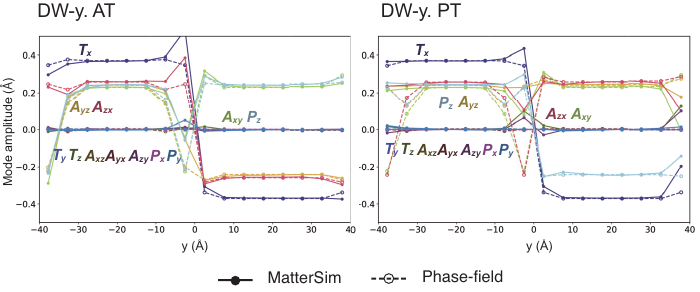}
  \caption{Mode-amplitude profiles of $\mathrm{DW}\text{-}y.PT$ and $\mathrm{DW}\text{-}y.AT$ after relaxation using MatterSim (solid lines) and phase-field (dashed lines), with Gaussian perturbations ($\sigma = 10^{-3}$\,\AA) added to each initial mode amplitude. The phase-field model also captures the tendencies toward decomposition.}
\end{figure}
\clearpage

\bibliography{hfo2_dw_references}